\documentclass[a4paper,twoside]{article}

\usepackage{epsfig}
\usepackage{subcaption}
\usepackage{calc}
\usepackage{amssymb}
\usepackage{amstext}
\usepackage{amsmath}
\usepackage{amsthm}
\usepackage{multicol}
\usepackage{pslatex}
\usepackage{apalike}
\usepackage{algorithm2e}
\usepackage[bottom]{footmisc}

\usepackage{acronym}
\usepackage{algorithmic}
\usepackage{cite}
\usepackage[noabbrev,capitalise]{cleveref}
\usepackage{comment}
\usepackage{graphicx}
\usepackage{textcomp}
\usepackage{xcolor}
\usepackage{url}
\def\BibTeX{{\rm B\kern-.05em{\sc i\kern-.025em b}\kern-.08em
    T\kern-.1667em\lower.7ex\hbox{E}\kern-.125emX}}

\usepackage{enumitem}
\usepackage{booktabs}

\usepackage{listings}

\usepackage{SCITEPRESS}

\definecolor{codegreen}{rgb}{0,0.6,0}
\definecolor{codegray}{rgb}{0.5,0.5,0.5}
\definecolor{codered}{rgb}{0.6,0,0}
\definecolor{backcolour}{rgb}{0.95,0.95,0.95}
\lstdefinestyle{mystyle}{
    backgroundcolor=\color{backcolour},   
    commentstyle=\color{codegreen},
    keywordstyle=\color{magenta},
    numberstyle=\tiny\color{codegray},
    stringstyle=\color{codered},
    basicstyle=\ttfamily\linespread{0.9}\scriptsize,
    breakatwhitespace=false,         
    breaklines=true,                 
    captionpos=b,                    
    keepspaces=true,                 
    numbers=none,                    
    numbersep=5pt,                  
    showspaces=false,                
    showstringspaces=false,
    showtabs=false,                  
    tabsize=2,
    xleftmargin=0pt,
    xrightmargin=0pt,
    columns=fullflexible,
    aboveskip=0pt,
    belowskip=0pt,
    breakindent=2em,
}
\acrodef{C2}{Command \& Control}
\acrodef{CTF}{Capture The Flag}
\acrodef{EDR}{Endpoint Detection and Response}
\acrodef{FP}{False Positive}
\acrodefplural{FP}[FPs]{False Positives}
\acrodef{IDS}{Intrusion Detection System}
\acrodefplural{IDS}[IDSes]{Intrusion Detection Systems}
\acrodef{MSSP}{Managed Security Service Provider}
\acrodefplural{MSSP}[MSSPs]{Managed Security Service Providers}
\acrodef{SIEM}{Security Information and Event Management}
\acrodef{SOC}{Security Operations Center}
\acrodefplural{SOC}[SOCs]{Security Operations Centers}
\acrodef{PCAP}{network traffic capture}
\acrodefplural{PCAP}[PCAPs]{network traffic captures}
\acrodef{T1}{Tier-1}
\acrodef{UI}{User Interface}
\acrodefplural{UI}[UIs]{User Interfaces}
\acrodef{gAI}{generative AI}

\newcommand{\toolname}[0]{{\small\textsc{SuriTrain}}\,}

\begin{document}

\title{\Large \bf \textsc{SuriTrain}: A Platform to Train Network Intrusion Detection Rule Engineers}

\author{\authorname{Koen T. W. Teuwen\orcidAuthor{0000-0002-6490-4768}, Tom Mulders\orcidAuthor{0009-0004-4387-3458}, Emmanuele Zambon\orcidAuthor{0000-0002-8079-4087} and Luca Allodi\orcidAuthor{0000-0003-1600-0868}}
\affiliation{Eindhoven University of Technology, Eindhoven, The Netherlands}
\email{\{k.t.w.teuwen, t.r.j.mulders, e.zambon, l.allodi\}@tue.nl}
}


\abstract{\acp{SOC} rely on rule-based detection methods like Suricata, whose rule quality significantly affects both alert volume and a \ac{SOC}'s effectiveness against evolving threats. Yet detection rule quality has received little attention, and rule engineering remains more art than engineering practice. To this end, this work proposes \toolname: a framework and platform helping instructors design rule-engineering exercises, monitor trainee progress, and identify actionable insights. We design, test, and evaluate \toolname with a professional \ac{SOC} and two \acp{MSSP}, reviewing insights the \ac{SOC}'s experts derive from using the platform in trainings. Interviews with the other \acp{MSSP} suggest \toolname aligns well with industry needs beyond the \ac{SOC}, and can integrate into diverse trainings.}

\onecolumn \maketitle \normalsize \setcounter{footnote}{0} \vfill

\section{\uppercase{Introduction}}

\acp{SOC} are sociotechnical environments where analysts, tools, and processes interact to detect and respond to security incidents~\cite{mitre-world-class-soc}. 
In many \acp{SOC}, rule-based \acp{IDS} like Suricata trigger alerts that \ac{T1} analysts must manually triage~\cite{give-me-structure}. Rule quality significantly impacts \ac{SOC} operations~\cite{99-false-positives}: poorly engineered rules generate excessive \acp{FP}, harming a \ac{SOC}'s capacity to process alerts on real attacks, and lack coverage for evolving threats~\cite{99-false-positives,matches-and-mismatched-socs}.
Poor rules also strain \ac{SOC} resources via extensive testing and maintenance, and the resulting \acp{FP} drive alert fatigue, analyst frustration, and turnover~\cite{matches-and-mismatched-socs,vielberth20-soc-systematic-study-open-challenges}.

Past research examines analyst workflows, rule quality, and alert fatigue, but writing rules itself receives comparatively little attention.
Detection engineering requires substantial training to develop rules that generalize well without overwhelming analysts.
Existing guidance from researchers~\cite{ruling-the-unruly} and practitioners~\cite{suricata-style-guide,snort-suricata-guide} offers principles for writing effective rules, but little support for how instructors should teach, assess, and aid rule engineering in real settings. 
To our knowledge, no tooling explicitly supports instructors in systematically training and evaluating detection engineers, though improving rule quality is as much an educational as a technical challenge: instructors need visibility into how trainees construct rules, how those rules generalize, and where problems arise.
To address this gap, we present \toolname, a framework and platform supporting training of rule engineers, guiding instructors through the stages of rule engineering trainings.
The platform lets instructors configure structured attack scenarios, collect performance data during trainings, and derive actionable insights on trainee behavior and rule quality, augmenting rather than replacing instructor judgment.

We evaluate \toolname through an expert-based qualitative study grounded in real-world practice: first in a live training at a collaborating \ac{SOC}, focusing on instructor understanding, perceived insightfulness, and usability; then via interviews with experts from two other major \acp{MSSP} assessing transferability to their workflows, constraints, and training cultures.\\
Concretely, we contribute:
\begin{itemize}[nosep,leftmargin=*]
\setlength\itemsep{0em}
\item \toolname, a framework and platform helping instructors train detection engineers via structured scenarios and insights into rule performance and writing workflows.
\item A qualitative evaluation with industry experts on instructional value, usability, and organizational fit across multiple \acp{MSSP}.
\item An overview of expert insights and future challenges in detection engineering.
\end{itemize}

\section{\uppercase{Background and Related Work}}
\label{sec:background_related}

\subsection{Security Operations \& Intrusion Detection}
\label{sec:background_soc_ids}
A \textit{\acl{SOC}} monitors an organization for cybersecurity incidents and may respond to them~\cite{mitre-world-class-soc}. \ac{SOC} services can be internal, but are often outsourced to \textit{\aclp{MSSP}} serving several organizations.
To process vast streams of network data and host logs, \acp{SOC} employ \textit{\aclp{IDS}} like Suricata~\cite{suricata} as a pre-filter retrieving possibly interesting events, or \textit{alerts}.
\textit{SOC analysts} analyze these alerts, relying partly on understanding why an \ac{IDS} triggers them and on additional contextual information~\cite{give-me-structure}.

Previous research identifies excessive \acs{FP} alerts as a key \ac{SOC} challenge that demotivates analysts and drives high turnover~\cite{matches-and-mismatched-socs, vielberth20-soc-systematic-study-open-challenges}; a 2024 study finds only $0.01\%$ of alerts are true attacks, while nearly half are benign triggers with no malicious intent~\cite{attack-attempts}.
\ac{IDS} accuracy heavily depends on how rules are written~\cite{99-false-positives}.
\acp{SOC} also lack skilled staff, partly from alert fatigue, and desire better training~\cite{matches-and-mismatched-socs, vielberth20-soc-systematic-study-open-challenges}.
This work addresses this gap with a training platform for rule engineers to promote rule quality and reduce alert fatigue.

\subsection{Detection Engineering}
\label{sec:background_detection_engineering}
\textit{Rule engineers} engineer rules (e.g., for \acp{IDS} like Suricata) or other detection methods as part of their profession, either in-house at a \ac{MSSP} or at ruleset distributors like Proofpoint whose rules feed many \acp{SOC}~\cite{ruling-the-rules}.
Interviews with \acp{MSSP} suggest coverage and specificity are rules' primary quality dimensions~\cite{alert-alchemy}, alongside resource intensity and time/capacity constraints on rule engineering.
A few rules raise the majority of alerts~\cite{ruling-the-rules}.
Further \ac{IDS} rule research shows rule quality significantly affects \acp{FP} likelihood and proposes six \textit{design principles}~\cite{ruling-the-unruly}: four target specificity (avoiding proxies for characteristics tied to malicious actions, distinguishing successful from unsuccessful attacks, throttling alerts to prevent flooding, and excepting benign traffic) and two target coverage (generalizing matched characteristics and avoiding fixed traffic positions for robustness). This work also introduces a linter for inadherence to these principles and best practices from the Suricata community~\cite{suricata-style-guide, snort-suricata-guide}.
Rules are commonly tested with at least one positive and one negative test at various stages to prevent \acp{FP}~\cite{panther-detection-engineer-rule-writing}, since detection performance may degrade over time~\cite{arp2022}.
Researchers have made efforts to partially automate rule generation~\cite{syrius-rule-generation}, including via \ac{gAI}~\cite{mitra2025falconautonomouscyberthreat}, which may affect future rule engineers' required skills.
These best practices shape \toolname's design, ensuring alignment with \ac{SOC} processes.

\subsection{\ac{SOC} Staff Evaluation \& Training}
\label{sec:background_soc_training_evaluation}
To address a lack of skilled \ac{SOC} staff, several works evaluate or train staff. SAIBERSOC performs end-to-end \ac{SOC} evaluations, injecting synthetic attacks and checking reported incidents~\cite{saibersoc}. Other works investigate cyber ranges for realistic cybersecurity training without affecting operations, replicating part of the infrastructure~\cite{cyber-range-use-cases}, applicable during onboarding to train defensive or offensive skills. Cyber ranges vary in features, from knowledge resources~\cite{cyber-range-lms} to automated scoring and feedback~\cite{cyber-range-scoring}, and are sometimes modeled as \acp{CTF} for engagement~\cite{cyber-range-ctf}. Glas et al.~\cite{complex-yet-attainable} propose six principles for exercises: \textit{active participation, realistic environment, scenario operations, knowledge resources, competition, and collaboration}.
Most cyber range work focuses on analysts rather than rule engineers: Vielberth et al.~\cite{digital-twin-cyber-range}, for instance, prototype a cyber range training \ac{SOC} analysts to write \ac{SIEM} query rules.
Although related work on cyber ranges for training analysts exists, to our knowledge no prior work helps instructors improve their cybersecurity trainings.

Previous work studies how rules are engineered by having participants engineer rules in CTF-style workshops on SuriCap, a gamified measurement platform that tests rules against visible and hidden \acp{PCAP} and gives automated feedback~\cite{how-its-made}. SuriCap serves research: it records submissions for offline analysis of engineering processes. \toolname builds on this approach but targets instructors, adding a framework guiding them from training design to evaluation, and near-live dashboards to derive insights into trainee performance and processes to steer current and future sessions.

Beyond \ac{SOC} contexts, general education research offers relevant principles. Rosenshine~\cite{rosenshine2012principles} emphasizes presenting material in small, scaffolded steps with guided and monitored independent practice. Biggs~\cite{biggs1996enhancing} proposes \textit{constructive alignment} between learning goals, activities, and assessment. Wiggins and McTighe~\cite{wiggins1998backward} argue for \textit{backward design}, starting from desired outcomes to determine instruction, exercises, and assessment. Black and Wiliam~\cite{black2009developing} develop \textit{formative assessment}, using evidence of student performance to adapt teaching and reveal misconceptions, skill gaps, or ineffective exercises.
We synthesize these domain-specific and general principles into a framework guiding how instructors effectively run rule-engineering trainings.

\section{\uppercase{The \textsc{SuriTrain}} Solution}
\label{sec:suritrain_solution}
To support training and evaluation of network detection engineering, we develop \toolname: a framework and open-source platform supporting it.\footnote{\url{https://github.com/Koen1999/suritrain}}
\toolname addresses common industry challenges (see \Cref{sec:background_soc_ids}) such as training skilled \ac{SOC} staff and reducing alert fatigue.

\subsection{Training Framework}
\label{sec:framework}
\begin{figure}[tbp]
    \centering
    \includegraphics[width=0.9\linewidth, trim={0.3cm 0.3cm 0.3cm 0.3cm},clip]{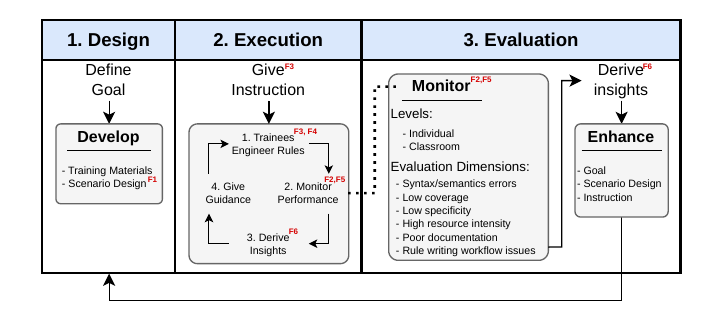}
    \caption{The \textsc{SuriTrain} framework for running training sessions.}
    \label{fig:framework}
\end{figure}

Based on \Cref{sec:background_related}, we define a framework helping instructors \textit{(1)} better design and execute trainings, and \textit{(2)} assess trainee performance through operationally meaningful dimensions. \Cref{fig:framework} depicts the stages instructors follow when organizing trainings and the evaluation dimensions used to assess detection engineers: three stages -- \textit{design}, \textit{execution}, \textit{evaluation} -- and six evaluation dimensions.

\subsubsection{Training stages}
\label{sec:framework_training_stages}
During \textit{design}, the training goal and materials are developed; \textit{execution} consists of instruction and hands-on guided practice; instructors reflect during \textit{evaluation} to improve future sessions.

\noindent\textit{Design.}
Instructors first define training goals based on operational needs and trainee experience, following backward design~\cite{wiggins1998backward}: novices may focus on syntax, specificity, or coverage, while experienced engineers may focus on resource intensity or rule interpretability. Instructors then prepare training materials (e.g., a lecture or handout) constructively aligned with goal and audience~\cite{biggs1996enhancing}, and design one or more hands-on scenarios, each comprising several \acp{PCAP} as tests for which trainees engineer rules that do (not) trigger alerts. Scenarios can be scaffolded to progressively increase difficulty, e.g., introducing new concepts in advanced ones~\cite{rosenshine2012principles}.

\noindent\textit{Execution.}
Training sessions commence with an instruction lecture, after which trainees practice hands-on: independently engineering detection rules for the prepared scenarios and iteratively refining them based on feedback from the instructor or other means (e.g., running rules on \acp{PCAP}). Instructors monitor this at the individual or classroom level, deriving insights they act on via on-the-spot feedback -- such monitored, guided practice helps trainees internalize skills~\cite{rosenshine2012principles}.

\noindent\textit{Evaluation.}
After a session, instructors reflect on how trainees engineered rules, following formative assessment theory~\cite{black2009developing}, again at the individual or classroom level. Classroom-level insights benefit future sessions by shaping the next session's goal, scenario design, and instruction based on whether the training goal was met.

\subsubsection{Evaluation Dimensions}
\label{sec:framework_evaluation_dimensions}
Instructors monitor trainee performance during and after training by assessing engineered rules along several dimensions: \textit{syntactical and semantical correctness} (whether a rule correctly uses detection engine syntax to achieve its goal); \textit{coverage} and \textit{specificity}, the main \ac{IDS} rule quality dimensions~\cite{alert-alchemy}, for which \cite{ruling-the-unruly} provides design principles; \textit{resource intensity} and \textit{documentation}, also considered by practitioners~\cite{alert-alchemy}; and \textit{rule-writing workflow}, relevant given time and capacity constraints on rule engineering teams~\cite{alert-alchemy}. We now discuss how instructors can assess each dimension.

\noindent\textit{Syntax and semantic correctness.}
Rules should be syntactically valid and semantically aligned. Common issues include \textit{(1) poor understanding of rule language} (e.g., nonexistent keywords) and \textit{(2) inappropriate detection keyword usage} (e.g., keywords used for the wrong traffic direction, or detection logic misaligned with the goal implied by rule metadata).

\noindent\textit{Coverage.}
Rules should generalize to attack variants. Low coverage arises from \textit{(1) lack of a generalized characteristic} (e.g., characteristics unrelated or not core to the attack, or overly narrow variants such as a specific exploit string instead of a pattern) or \textit{(2) not detecting characteristics at a generalized location} (e.g., inspecting a single parameter when an attack could occur in any~\cite{ruling-the-unruly}).

\noindent\textit{Specificity.}
Rules should minimize \acp{FP}. Low specificity stems from \textit{(1) lack of alert throttling}, \textit{(2) proxy indicators} extrinsic to attacks (e.g., User-Agents), \textit{(3) no consideration of attack success}, or \textit{(4) missing exceptions for known benign triggers}~\cite{ruling-the-unruly}.

\noindent\textit{Resource intensity.}
Rules should perform well operationally. Instructors can evaluate whether rules \textit{(1) use computationally expensive constructs} when simpler alternatives exist (e.g., {\small\texttt{pcre}} instead of {\small\texttt{content}} with {\small\texttt{depth}}), \textit{(2) fail to optimize detection logic evaluation} (e.g., poor or missing {\small\texttt{fast\_pattern}} selection)~\cite{alert-alchemy}, or \textit{(3)} apply deep packet inspection to irrelevant traffic (e.g., lacking protocol, IP, or port constraints).

\noindent\textit{Documentation.}
Rules should be documented for interpretability and maintainability by \ac{SOC} staff. Issues include \textit{(1) lack of appropriate metadata} (e.g., unclear rule messages, missing threat intelligence references or detection logic explanations, or unclear variable names such as for {\texttt{xbits}}) and \textit{(2) convoluted detection logic} (e.g., overly complex regular expressions, manual protocol parsing instead of dedicated keywords, or missing traffic constraints)~\cite{alert-alchemy}.

\noindent\textit{Rule-writing workflow.}
This dimension captures refinement process quality: \textit{(1) lacking a clear refinement trajectory} (e.g., random changes, switching strategy without justification, or repeatedly reverting the same changes), \textit{(2) unresponsiveness to feedback} (e.g., ignoring syntax errors or failed tests), or \textit{(3) failing to balance coverage, specificity, and resource intensity} (e.g., prioritizing specificity over coverage).

Collectively, these dimensions let instructors evaluate detection engineers in ways meaningful to \ac{SOC} environments, providing actionable feedback that helps trainees understand not only whether rules work in vitro, but whether they suit production deployment -- and let instructors improve future trainings accordingly.

\subsection{Training Platform}
\subsubsection{Functionalities}
\label{sec:goals_functionalities}
\label{sec:design_requirements}
Complementing the framework, the platform helps instructors evaluate trainees and their rules by turning training data into actionable insights, per the framework's evaluation dimensions, to improve current and future trainings.

\Cref{tab:functionalities} summarizes how the platform's six core functionalities, mapped to the framework in \Cref{fig:framework}, support each stage. The appendix stipulates five non-functional requirements constraining their implementation, following best practices from \Cref{sec:background_soc_training_evaluation}.

\begin{table}[tbp]
    \caption{Functionalities of the \toolname platform}
    \label{tab:functionalities}
    \centering
    \resizebox{\linewidth}{!}{
    {\footnotesize
    \begin{tabular}{lp{0.65\linewidth}p{0.325\linewidth}}
        \toprule
        \textbf{ID} & \textbf{Description} & \textbf{Stage(s)} \\
        \midrule
        \textbf{F1} & Configures detection scenarios and tests with descriptions and data. & 1\\
        \textbf{F2} & Evaluates rule generalizability. & 2, 3 \\
        \textbf{F3} & Access to training materials. & 2 \\
        \textbf{F4} & Delivers on-demand feedback on rule correctness, specificity, and coverage. & 2 \\
        \textbf{F5} & Tracks rule engineer progression. & 3 \\
        \textbf{F6} & Provides actionable insights to instructors. & 2, 3 \\
        \bottomrule
    \end{tabular}
    }
    }
\end{table}

The platform lets instructors define \textit{scenarios} from incident and benign data for realistic rule engineering (\textbf{F1}), optionally adding context rule engineers normally have (e.g., for the \ac{PCAP}). Scenarios can have any number of \textit{tests} for specificity and coverage; to assess generalizability (\textbf{F2}), the platform distinguishes \textit{visible} tests, for iterative development, from \textit{invisible} (hidden) tests on unseen traffic -- letting instructors give trainees realistic scenarios where rules cannot be designed for future data (\Cref{sec:background_related}).

The platform gives trainees knowledge resources (\textbf{F3}), e.g., an instructor-provided PDF and rule syntax documentation, and automatically flags syntactical problems, highlighting syntax to aid understanding of rule structure (\textbf{F4}). It also tests rules against configured visible tests and reports results, further engaging trainees.

The platform stores all trainee-submitted rules and test results (\textbf{F5}), analyzing rules with the tool~\footnote{\url{https://suricata-check.teuwen.net}} from \Cref{sec:background_detection_engineering} to detect deviations from design principles, then exposing results to trainees via a competitive leaderboard and to instructors via dashboards giving a near-live overview to steer current and future trainings (\textbf{F6}).

\subsubsection{Components \& Implementation}
\label{sec:components_implementation}

\begin{figure}[tbb]
    \centering
    \includegraphics[width=0.95\linewidth, trim={0.3cm 0.20cm 0.3cm 0.15cm}, clip]{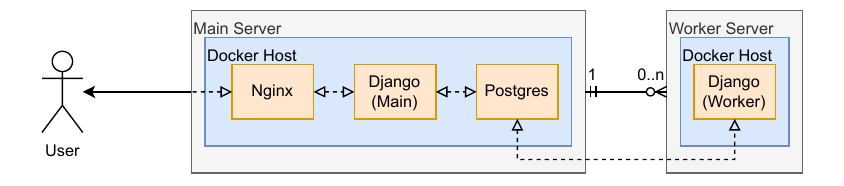}
    \caption{\toolname components and deployment architecture.}
    \label{fig:implementation}
\end{figure}

\toolname consists of a backend and a frontend, with five major \textit{Components}: three in the frontend (instructor \ac{UI}, trainee \acp{UI}, and performance tracking), one in the backend (rule testing), and one for deployment. Each component implements several functionalities for specific user types.
\Cref{fig:implementation} depicts \toolname's technical implementation, including adopted services and technologies; frontend and backend are implemented as a website within the Django~\cite{django} framework.

\noindent\emph{Deployment.}
The \textit{deployment configuration} component offers options tailoring the trainee experience and a Docker Compose~\cite{docker} setup enhancing adaptability, scalability, and portability. \Cref{fig:implementation} shows \toolname optionally deploying any number of extra rule-testing backend instances on extra workers alongside the main server, though all services can also run on a single server.

\begin{figure*}[!tbp]
    \centering
    \includegraphics[width=0.8\textwidth]{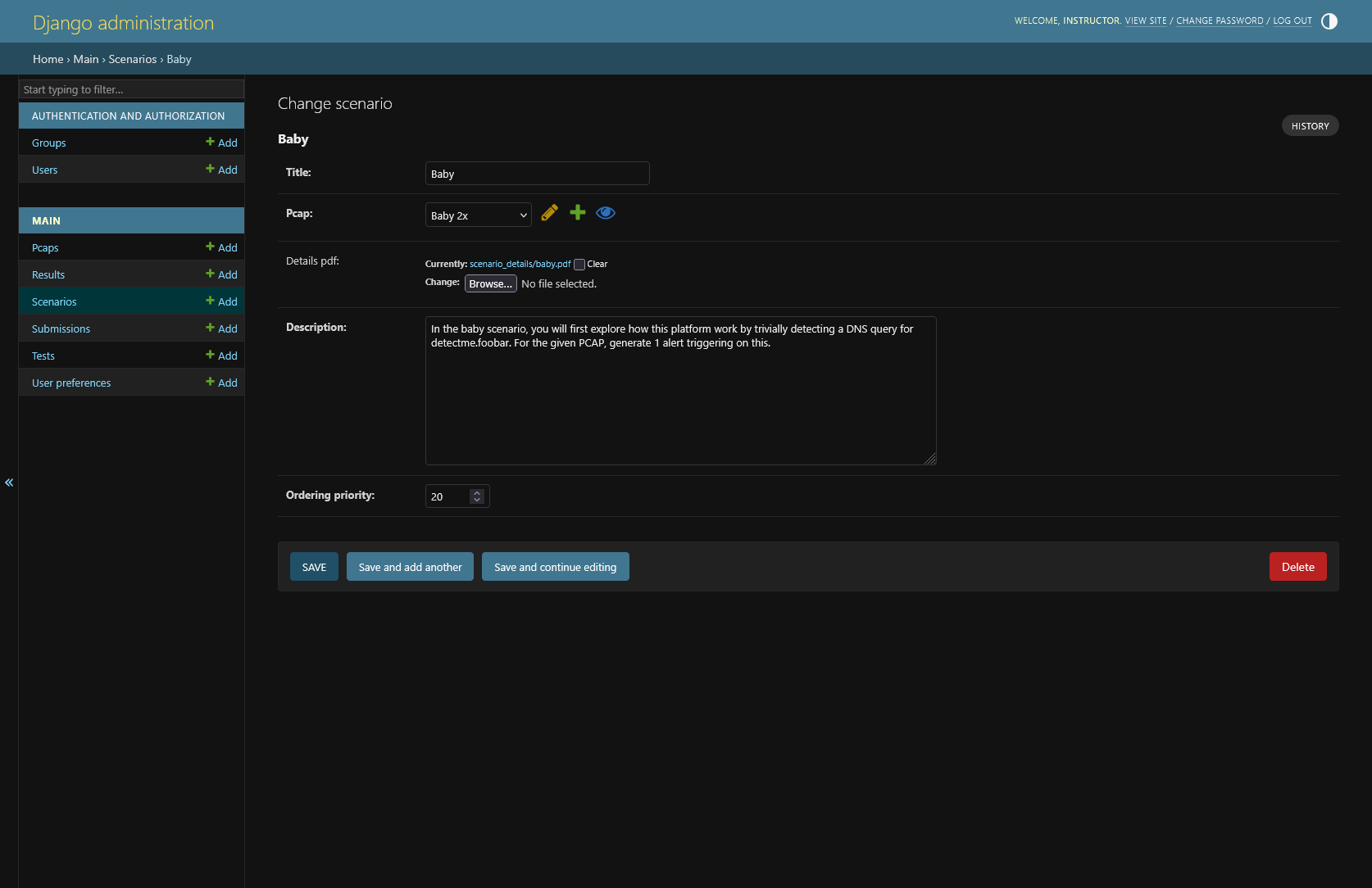}
    \caption{\toolname's instructor \ac{UI}: left panel lists data objects for constructing scenarios or managing trainee accounts; main window shows scenario creation, including attachment files.}
    \label{fig:admin-ui}
\end{figure*}

\noindent\emph{Frontend components.}
Instructors use the \textit{instructor \ac{UI}} component, built on the Django admin site, to define scenarios and tests -- including tests hidden from trainees to assess rule generalizability -- for different use-cases (snapshot in \Cref{fig:admin-ui}).

\begin{figure*}[htbp]
    \centering
    \includegraphics[width=\textwidth]{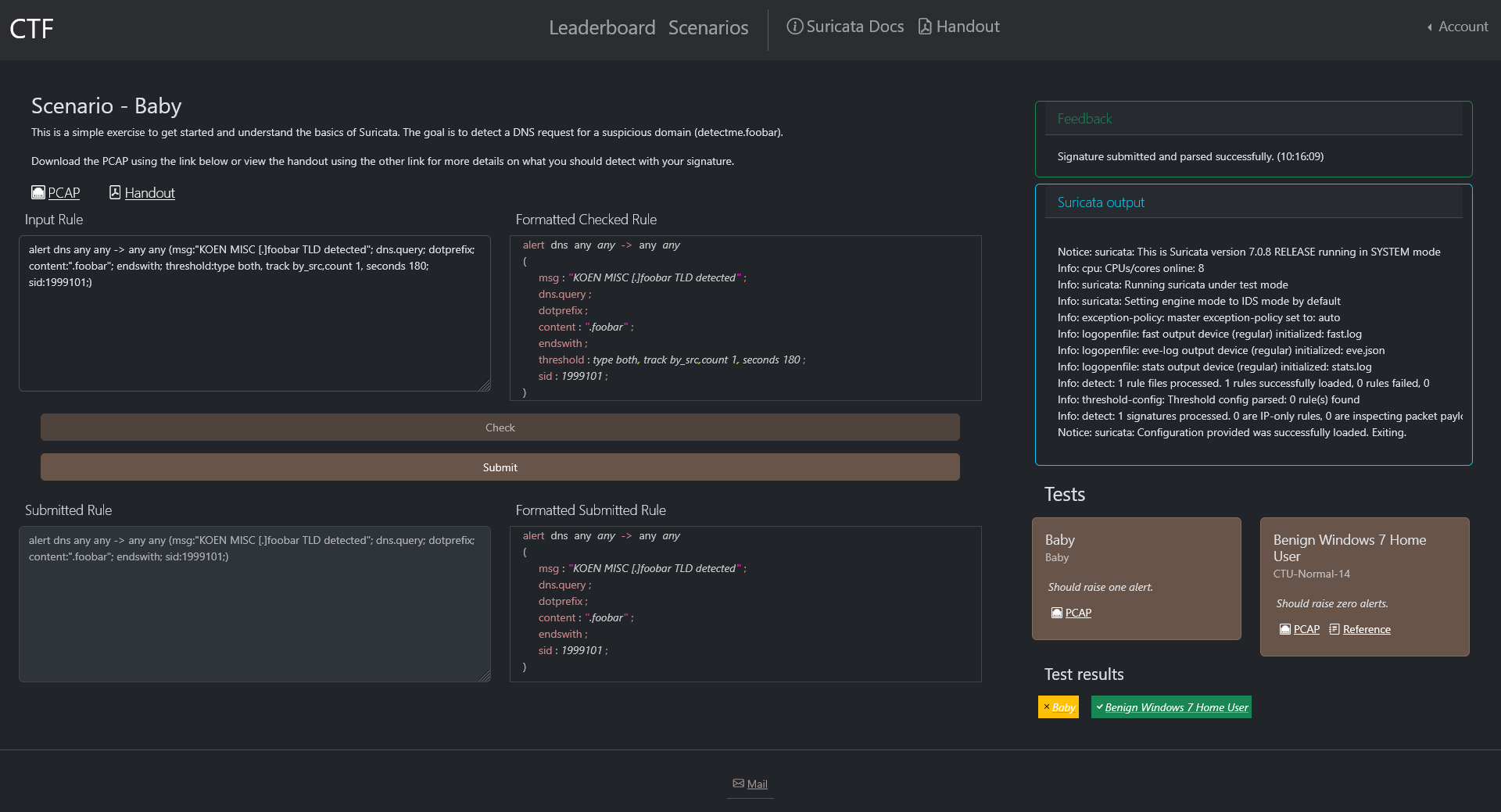}
    \caption{\toolname's trainee \ac{UI}: menu bar with resources, scenario description, original and highlighted inputs, test descriptions/results.}
    \label{fig:scenario-ui}
\end{figure*}

The \textit{trainee \ac{UI}} component is designed to engage trainees engineering rules, keeping relevant information accessible from a single page (\Cref{fig:scenario-ui}). The top menu bar links to an instructor-supplied handout and the Suricata documentation, with the scenario description on the top left. Users can download \acp{PCAP}, inspect traffic in Wireshark, and download a scenario-specific handout. Checking or submitting a rule in the upper-left input box triggers feedback in the upper right: syntax highlights and Suricata output flagging syntactical errors. On submission, the lower-left boxes show the latest submission, and the bottom right shows test results, including expected outcomes and PCAPs. Notifications (lower left) flag updated feedback that might otherwise be missed amid incremental or similar changes.

\begin{figure*}[!tbp]
    \centering
    \includegraphics[height=0.8\textheight]{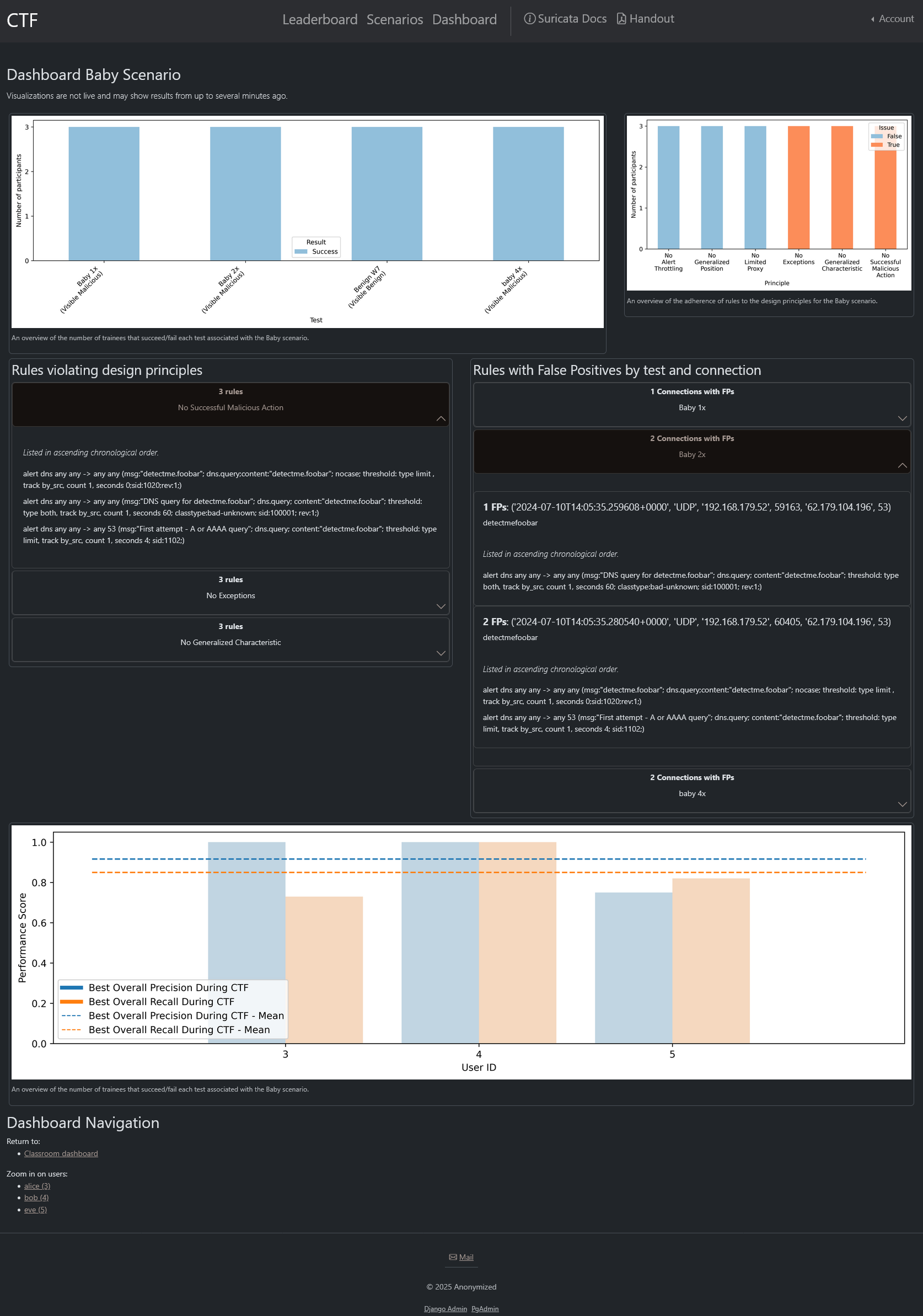}
    \caption{\toolname's dashboard \ac{UI}: visualizations also shown in \Cref{sec:case_study}, collapsible views inspecting flagged rules (middle), navigation between dashboard views (bottom).}
    \label{fig:dashboard-ui}
\end{figure*}

The \textit{performance tracking} component includes a leaderboard, visible to instructors and trainees, boosting engagement via competition, and an instructor dashboard for training insights. The dashboard has three hierarchical \textit{views}: \emph{(1) training}, \emph{(2) scenario}, and \emph{(3) trainee}. Navigation starts from the training view, showing trainees' specificity and coverage on (in)visible tests across scenarios and common syntactical errors. Instructors can zoom into a scenario view, inspecting trainee and per-test performance, rules violating design principles~\cite{ruling-the-unruly}, and \acp{FP}. From there, the trainee view summarizes the rule-writing process over time alongside specificity and coverage, with a breakdown of changes at each submission/check (e.g., payload matching, flow properties, IP addresses, thresholding, metadata) linked to performance changes. Functionalities of the dashboard and how they support the evaluation and training of rule engineers is further detailed in Section~\ref{sec:insights_utility}. An example scenario view is in \Cref{fig:dashboard-ui}.

\noindent\emph{Backend components.}
The \textit{rule testing} component is a distributed backend supporting multiple workers (\Cref{fig:implementation}) that concurrently evaluate rules, scaling to more trainees or tests while giving swift feedback on visible tests. Workers only test submitted rules against configured tests by running Suricata, and connect to a Postgres~\cite{postgres} database on the main server that handles worker concurrency and stores all trainee-submitted rules for the performance tracking component.

\section{\uppercase{Evaluation Methodology}}
\label{sec:methodology}

We evaluate \toolname via an expert-based qualitative study with practitioners from three \acp{SOC}, to (1) assess its utility in training at a collaborating \ac{SOC}, and (2) examine transferability to other \acp{MSSP}. We interview five experts with decades of industry experience, responsible for training prospective \ac{SOC} staff and supervising rule engineering (\Cref{sec:study_subjects}). We first interview two experts from the \ac{SOC}, grounded in an application scenario where it runs training exercises using \toolname (\Cref{sec:methodology_case_study}); we then interview three experts from two independent \acp{MSSP} to evaluate applicability beyond the \ac{SOC} (\Cref{sec:methodology_external_evaluation}).

\subsection{Participants}
\label{sec:study_subjects}
We recruit expert rule engineers across Northern Europe.
The collaborating \ac{SOC} regularly recruits interns as junior \ac{T1} analysts from affiliate MSc-level cybersecurity programs, common given high turnover, partly from alert fatigue~\cite{vielberth20-soc-systematic-study-open-challenges}; as part of onboarding, they train on network rule engineering to understand triggered alerts.
We collaborate with this \ac{SOC} to run \toolname training sessions and evaluate the resulting insights.
\emph{Expert~1A} is a Tier 2 analyst at the \ac{SOC} who runs onboarding trainings for \ac{T1} analysts and handles threat hunting and incident verification/reporting.
\emph{Expert~1B} held an industry CTO position at a network intrusion detection company, with decades of background in \ac{IDS} development, protocol analysis, and detection engineering; he now works at the \ac{SOC} in a managerial role and is an \ac{IDS} professor at a technical university.

To further contextualize \toolname, we contact two major \acp{MSSP} offering security monitoring, forensics, incident response, and penetration testing, interviewing three of their security engineering experts. \emph{Expert~2} has eight years' experience and works in a team creating new use-cases and rules while evaluating and enhancing existing ones. \emph{Expert~3A} and \emph{Expert~3B} work at the same \ac{MSSP} in different roles and seniority: \emph{Expert~3A}, with six years of experience, is the primary detection engineer for network detection rules; \emph{Expert~3B} is a security researcher with nearly twenty years at the \ac{MSSP} and over ten writing rules in various roles.

\subsection{Application Scenario}
\label{sec:methodology_case_study}
The application scenario is organized and executed by \emph{Expert~1A}, who trains junior analysts at the \ac{SOC}. The trainee population consists of computer science BSc and MSc students in security courses, joined by junior \ac{SOC} staff. This study focuses on how expert instructors perceive \toolname and its insights, not trainee performance; the trainee pool mirrors beginner-level security workers typically recruited and trained by the \ac{SOC} and industry~\cite{mitre-world-class-soc}. Using training data, we evaluate the platform via interviews with \emph{Experts~1A and 1B}.

\paragraph{Preparation \& Setup.}
\label{sec:scenarios}
\emph{Expert~1A} configures \toolname with the four scenarios and \acp{PCAP} of a prior rule engineering study~\cite{how-its-made}: one introductory scenario familiarizing trainees with the platform, and three covering distinct attack tactics.
The Reconnaissance scenario targets {\small\texttt{phpinfo}} information disclosures on servers running various PHP versions.
Failed disclosure attempts serve as benign tests.
The Initial Access scenario targets a malspam page starting a Guildma/Astaroth download.
The \ac{C2} scenario targets AsyncRAT TLS traffic.
Benign tests further include captures of Windows~7 and Debian hosts and of visits to the Alexa top 1000 domains. Visible tests contain the oldest or most common traffic, supporting iterative refinement, while hidden tests contain more recent, rarer, or evasive instances, evaluating whether rules generalize beyond observed examples.
Trainees focus on detection-relevant (e.g., payload patterns) rather than metadata (e.g., {\small\texttt{msg}}) rule keywords.

\paragraph{Execution.}
Trainees receive a 25-minute instruction on Suricata rule engineering fundamentals, then one hour to engineer rules for configured scenarios, with \emph{Expert~1A} available in person for guidance while \toolname collects interaction and evaluation data.

\paragraph{Interviews.}
After the training sessions, the first author conducts semi-structured interviews with \emph{Experts~1A} and \emph{1B}, both with dashboard access for assessment. Experts review the same \toolname visualizations and analytics from the training session, interpreting the data, assessing its relevance for training rule engineers, and reflecting on its impact on training practices; \emph{Expert~1A} also reflects on configuring the platform and organizing training. We report the resulting themes, usability observations, and perceived instructional value in \Cref{sec:case_study}.

\subsection{Interviews with other \acp{MSSP}}
\label{sec:methodology_external_evaluation}

To assess transferability of \toolname beyond the collaborating \ac{SOC}, we conduct semi-structured interviews with \emph{Experts~2}, \emph{3A}, and \emph{3B} from two independent \acp{MSSP}, examining current training practices, tooling, workflow constraints, and unmet needs. Interviews first ask about participants' background and role in training or supervising rule engineers, and how rule engineering is taught, assessed, and monitored at their organizations. We then present \toolname, including its workflow and representative visualizations from the application scenario, asking participants to assess its usefulness, potential integration into existing training, and broader applicability, while soliciting feedback on limitations and enhancements within and beyond its scope. We report results in the discussion (\Cref{sec:external_evaluation}).

\noindent\emph{Ethical Considerations.}
\label{sec:ethics}
This research had ethical approval from our institution's review board (approval number ERB2024MCS34). We gathered informed consent from experts to interview and anonymously quote them, and from all trainees; participants were assured the study would not affect their study/work conditions, with trainee participation non-obligatory and consent withdrawable anytime. After data collection and correlation, personal information is removed and data anonymized.

\section{\uppercase{Application Scenario with the \ac{SOC}}}
\label{sec:case_study}

\subsection{\textsc{SuriTrain} Setup Experience}
\label{sec:case_study:setup_experience}
According to \emph{Expert~1A}, deploying \toolname \textit{``was fairly easy''} because \textit{``the steps were clear,''} and defining scenarios \textit{``was fairly intuitive,''} though \textit{``especially in the beginning, quite some work''} was needed to \textit{``upload a number of documents''} and \textit{``link them to the exercise.''} He did not see these initial \textit{``repetitive steps''} as problematic, since \textit{``once you've done that, you don't have to touch it again''} and can \textit{``reuse it the next time.''} He found the trainee-facing platform \textit{``very easy to use, but also fun to use and quite intuitive''}, and considered \toolname \textit{``definitely''} adaptable since instructors can \textit{``create their own scenarios''} tailored to trainees' experience level. \emph{Expert~1A} believes \toolname simplifies organizing a training since it \textit{``takes away a lot of the complexity and allows you to focus on what's important for the training,''} noting that \textit{``without this tool''}, trainees would have to \textit{``install Suricata .. and know how the command line works.''} He also believes it \textit{``really helps''} when scaling to more trainees, since instructors \textit{``cannot really give personal attention in a big group''}, by helping him \textit{``identify patterns''} to address problems more effectively.

Regarding the dashboard's three views, \emph{Expert~1A} found \textit{``jumping between the pages is intuitive''} and the views themselves \textit{``pretty intuitive,''} with relevant information accessible \textit{``especially in these deep-dive views for the scenarios or individuals.''} He saw the dashboard as providing actionable insights: if \textit{``most of them [trainees] are failing a specific test due to one specific keyword not being used, then you might just present that in front of everyone''} to steer the session. He considers it \textit{``very important''} to \textit{``see live''} training progress, since if \textit{``people don't ask questions, .. it's going to be really hard to identify issues,''} whereas post-training feedback is problematic because \textit{``then they don't practice it anymore and then probably don't think about it.''} \emph{Expert~1A} said he would \textit{``definitely''} use the platform again \textit{``with new interns''}; it is now part of the collaborating \ac{SOC}'s professional trainings.

\subsection{Insights \& Utility}
\label{sec:case_study:insights}
\label{sec:insights_utility}

To illustrate how \toolname supports the goals of \Cref{sec:goals_functionalities}, we interview \emph{Experts~1A and 1B} on insights they derive from the \toolname dashboard using application scenario data. Per the framework's individual and classroom monitoring levels, these fall into two types: specific needs of individual trainees \textbf{\textit{(S)}}, and common areas for improvement in (future) trainings \textbf{\textit{(C)}}. We present a representative selection of figures and listings from the dashboard the experts comment on.
\subsubsection{Example~1: Identifying struggling trainees}
\begin{figure*}[tbp]
    \centering
    \includegraphics[width=0.8\linewidth]{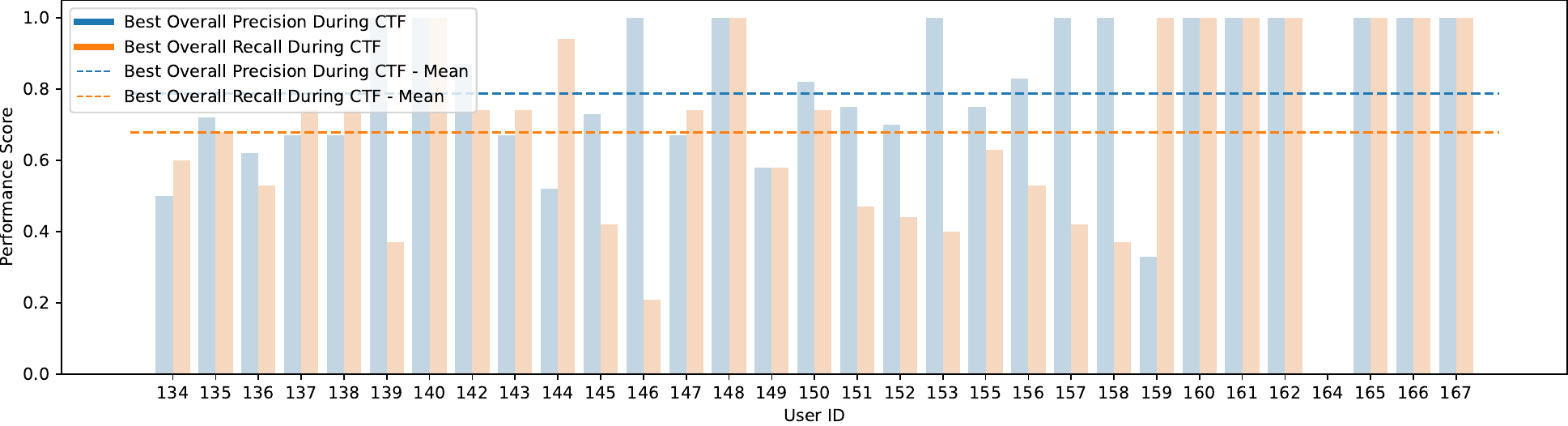}
    \caption{Trainees' precision and recall relative to the average.}
    \label{fig:individuals_precision_recall}
\end{figure*}

\Cref{fig:individuals_precision_recall} exemplifies how \toolname helps instructors assess specificity and coverage of all trainees across scenarios against the average. Experts observe mean trainee precision/recall of $0.7-0.8$, with some underperforming -- e.g., trainee $136$, below average on both. Alternative metrics, like time to pass visible tests, could yield further insights.

\begin{figure}[tbp]
    \centering
    \includegraphics[width=0.9\linewidth]{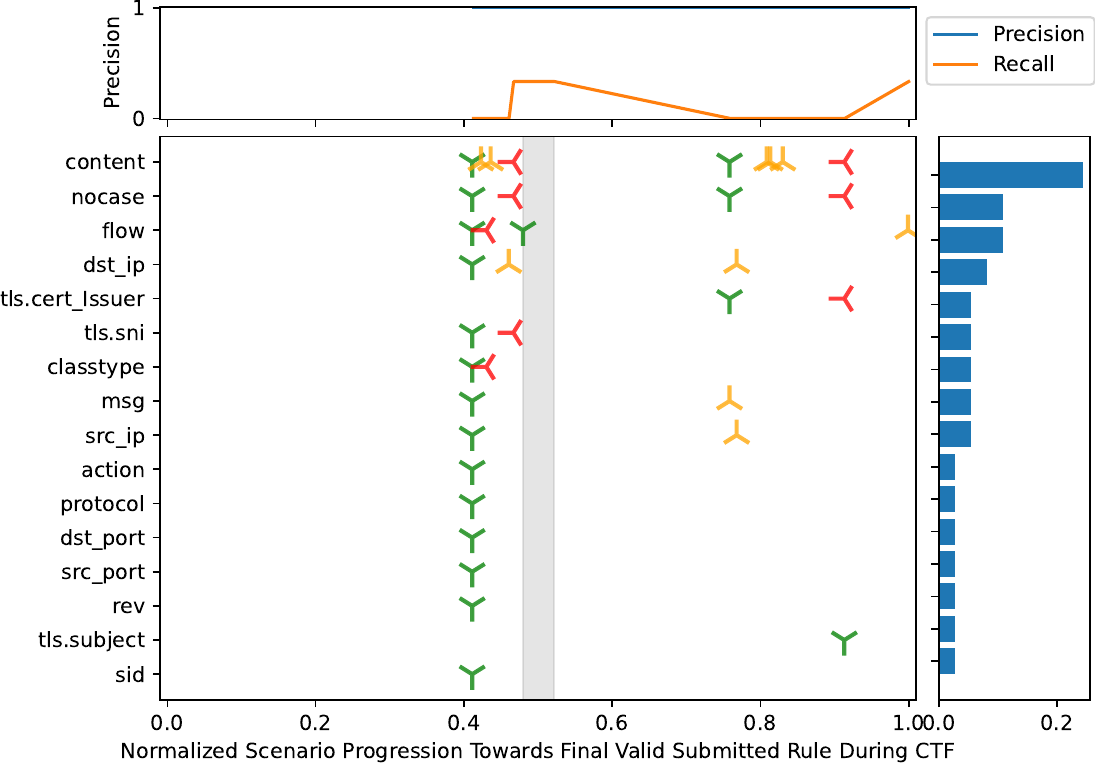}
    \caption{Rule engineering process followed by trainee $136$, struggling with the \ac{C2} scenario.}
    \label{fig:participant_pool_136_RAT_process}
\end{figure}

\Cref{fig:participant_pool_136_RAT_process} exemplifies how \toolname lets instructors assess trainee $136$'s rule-writing workflow for the \ac{C2} scenario (\textbf{F5}). The main subplot shows which keywords change when -- green, yellow, and red triangles indicate addition, modification, and removal -- while the right subplot shows how often each keyword changes; changes begin after an initial design period, the upper subplot depicts evolving rule performance, and the gray area marks a period with multiple simultaneous rules (so no keyword changes register then). \emph{Expert~1A} said of this visualization that he \textit{``likes these charts .. where you have this timeline and the things that [the trainee] changed because that can tell you a lot.''}

\noindent\emph{\textbf{Insight~S-1}: Helping trainees choose and implement detection characteristics.}
\emph{Expert~1A} infers from the directionless process in \Cref{fig:participant_pool_136_RAT_process} that the trainee \textit{``definitely has a trouble understanding how to use Suricata in general''} and, given the increased recall at the end, \textit{``managed to figure it out along the way a little bit.''} Observing the trainee's focus on detection logic -- frequently changing {\small\texttt{content}} and adding/removing buffer keywords like {\small\texttt{tls.sni}} and {\small\texttt{tls.cert\_issuer}} -- \emph{Expert~1A} notes they underwent \textit{`a very painful process .. with a lot of trial and error.''} \emph{Expert~1B} understands the trainee was \textit{``trying to find the characteristic that would work within the certificate,''} and that although \textit{``maybe the idea''} for the detection logic was right, \textit{``the implementation of the rule itself was buggy.''} Instructors can use this to guide trainees in selecting and implementing detection characteristics.

\subsubsection{Example~2: Inappropriate usage of generative AI}
\begin{figure}[!bp]
    \centering
    \includegraphics[width=0.9\linewidth]{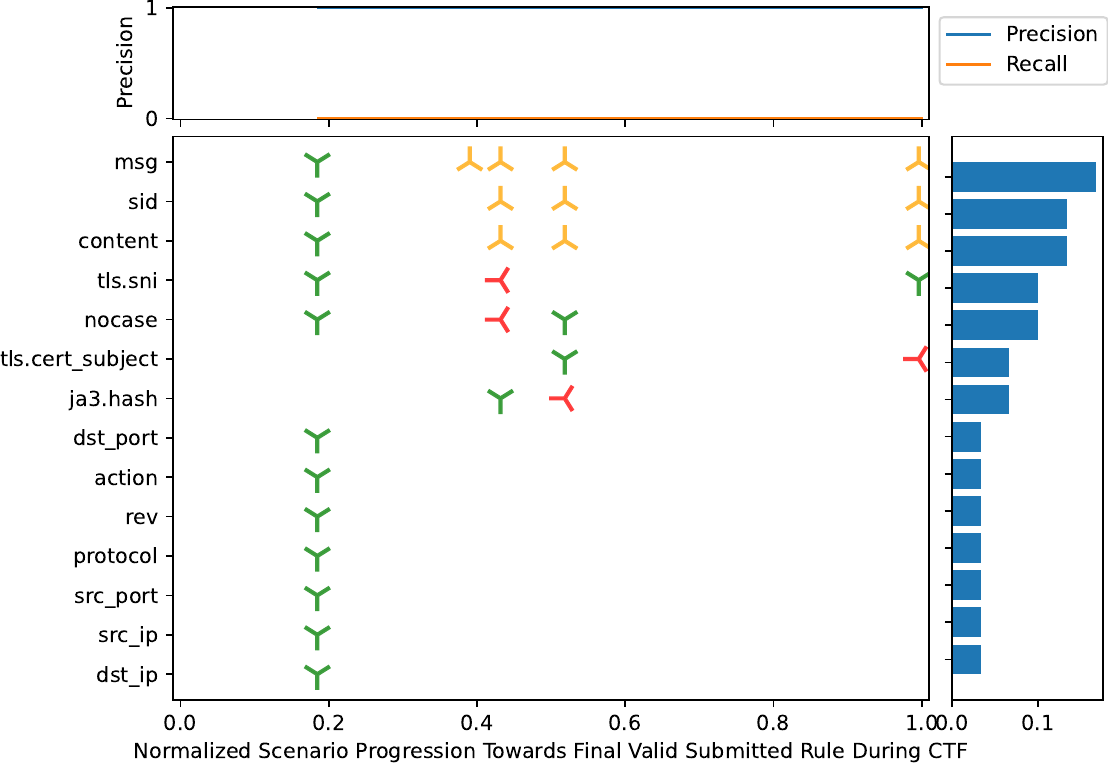}
    \caption{Rule engineering process of a junior trainee in the \ac{C2} scenario, likely driven by generative AI.}
    \label{fig:participant_pool_167_RAT_process}
\end{figure}

Next, \emph{Experts~1A and 1B} consider a junior trainee's rule for the \ac{C2} scenario, depicted in \Cref{fig:participant_pool_167_RAT_process} akin to \Cref{fig:participant_pool_136_RAT_process}.
\emph{Expert~1B} says that when implementing rules, \textit{``the very first thing that anyone would do is to act on the effectiveness of the signature before thinking about fields that are perceived .. less critical like the message,''} a \textit{``finishing touch in the rule rather than the start of a rule''.}
\toolname shows instructors that the trainee makes many changes to non-functional keywords such as {\small\texttt{msg}} and {\small\texttt{sid}}, which \emph{Expert~1B} describes as unnatural; \emph{Expert~1A} concludes \textit{``this is the result of using \ac{gAI}, most likely.''}

\noindent\emph{\textbf{Insight~S-2}: Stimulating trainees to think critically.}
Instructors can also inspect raw submitted rules in the dashboard for insight into trainees' rule-writing workflows and rules' semantical correctness.
\Cref{fig:llm_rules} shows the rules submitted in this process, well-formatted per Suricata syntax; inspecting them reveals to \emph{Expert~1B} that they reference domains unrelated to the attack (e.g., {\small\texttt{suspicious.example.com}}) since \textit{``the trainee didn't even bother to replace the content with the correct one.''}
Given the poor semantical alignment and irrelevant documentation changes, \emph{Experts~1A and 1B} believe this participant misused \ac{gAI}; \emph{Expert~1B} would respond by \textit{``encouraging the student to think with their own head rather than asking the chatbot to solve their problem.''}
\toolname helps instructors understand how trainees implement rules and respond accordingly.

\begin{figure}[tbp]
\begin{lstlisting}
alert tls any any -> any any (msg:"C2 RAT TLS connection detected";tls.sni; content:"suspicious.example.com"; nocase;sid:1000002; rev:1;)
alert tls any any -> any any (msg:"RAT C2 TLS connection detected via certificate subject";tls.cert_subject; content:"CN=malicious.example.com"; nocase;sid:1000004; rev:1;)
\end{lstlisting}
    \caption{Rules from a trainee likely resulting from \ac{gAI}.}
    \label{fig:llm_rules}
\end{figure}

\noindent\emph{\textbf{Insight~C-1}: Educating on appropriate generative AI applications.}
Beyond on-the-spot encouragement to think critically, instructors can use this to enhance instruction. As AI-driven rule generation advances (\Cref{sec:background_detection_engineering}), rule engineers' typical workload and required skills may change: \emph{Experts~1A and 1B} learned trainees will attempt to use \ac{gAI}, currently perhaps unsuitable for deriving entire rules but useful for quickly retrieving or summarizing Suricata syntax or rule examples. Instructors can use this by adapting training materials to teach trainees to apply \ac{gAI} successfully. \emph{Expert~1A} remarks that \textit{people are going to use [\ac{gAI}],''} and thinks \textit{``it might be worthwhile to include a bit in the training on how to use it''} so trainees learn to \textit{``use it well''}; noting trainees currently \textit{``didn't apply it to the specific scenario,''} he sees value in teaching them to apply generated template rules to specific scenarios.

\subsubsection{Example~3: Rule overengineering}
\begin{figure}[!bp]
    \centering
    \includegraphics[width=1.0\linewidth]{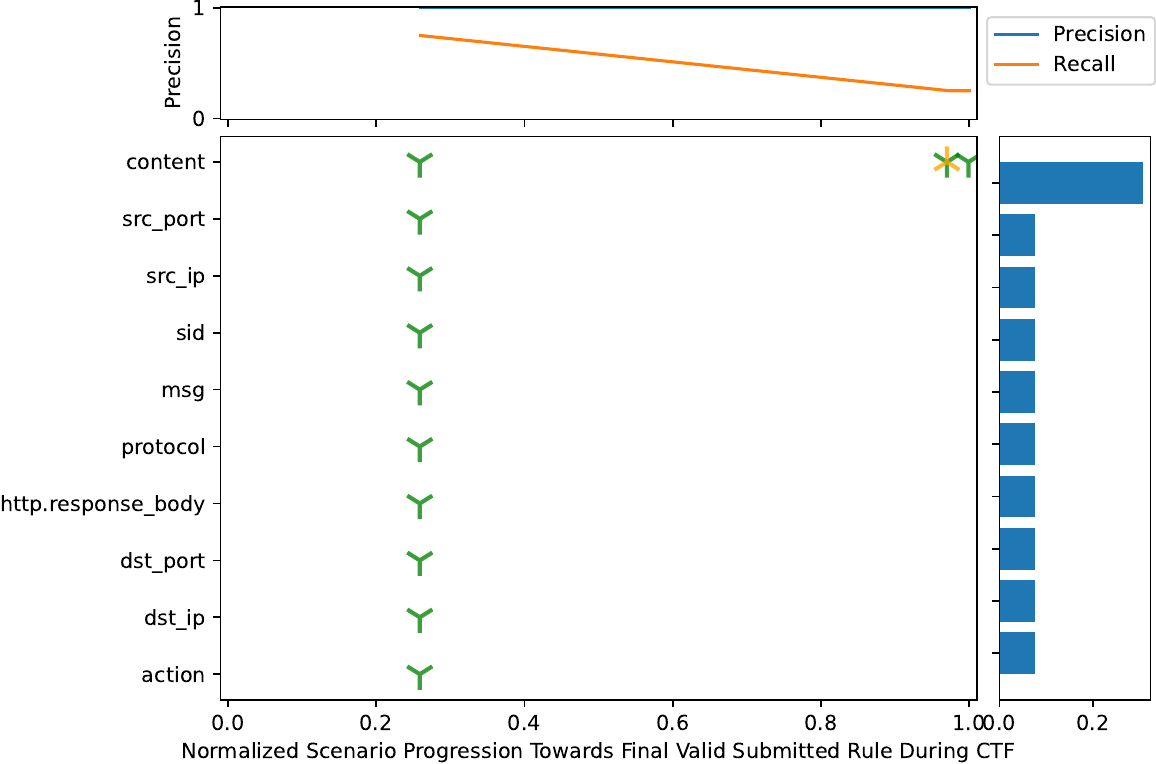}
    \caption{Rule engineering process of an experienced trainee in the Initial Access scenario.}
    \label{fig:participant_pool_16_Malspam_Download_process}
\end{figure}

To exemplify \toolname's applicability beyond juniors, experts comment on a rule for the Initial Access scenario engineered by an experienced \ac{SOC} professional who participated in a prior study~\cite{how-its-made}, depicted in \Cref{fig:participant_pool_16_Malspam_Download_process}, similar to \Cref{fig:participant_pool_136_RAT_process}.
The figure depicts a straightforward process with three rule revisions, the last two each adding a {\small\texttt{content}} keyword, making the rule more specific but reducing coverage (\Cref{fig:overengineered_rules}). \emph{Expert~1B} sees \textit{``the attempt from one rule to the other to add the style display''} as \textit{``a clear indication of wanting to make the rule more specific,''} while \emph{Expert~1A} describes the newly added content matches as \textit{``not unique to the malware''} and thus making \textit{``the rule more specific than it has to be.''}

\begin{figure}[htbp]
\begin{lstlisting}
alert http any any -> any any (http.response_body; content: "data:application/application/x-msdownload";)
alert http any any -> any any (http.response_body; content: "style=\"display:none\""; content: "href=\"data:application/application/x-msdownload"; content: "download=\"NFStock";)
\end{lstlisting}
    \caption{First and final revisions by an experienced trainee overengineering a rule, reducing coverage.}
    \label{fig:overengineered_rules}
\end{figure}

\noindent\emph{\textbf{Insight~C-2}: Educating on balancing coverage and specificity.}
Instructors can use such insights to educate trainees on attack mechanics and how possible characteristics relate to incidents. \emph{Experts~1A and 1B} learned even experienced subjects can struggle to balance specificity and coverage; \emph{Expert~1A} thinks for future trainings, \textit{``it's good to warn people''} that \textit{``once you have something that is unique for a signature, it's okay to leave it at that.''}

\subsubsection{Example~4: Common syntactical errors}
Beyond individual trainees, \toolname also enables classroom-wide insights. Since the platform automates syntactical rule validity assessment by collecting and parsing Suricata output (\textbf{F4}), it identifies common invalidating errors, normalizing error messages via regular expressions to hide scenario/rule-specific details before aggregating them to determine how common each error group is.

\noindent\emph{\textbf{Insight~C-3}: Tailoring trainings to trainees' skill-levels.}
\Cref{fig:common-errors} highlights two common error messages, helping instructors assess syntactical rule correctness. During the scenario, $25$ trainees at some point wrote rules lacking a {\small\texttt{sid}} value, helping instructors understand \textit{``the level of the people who did this exercise''}, which is \textit{``not great''} according to \emph{Expert~1B}. Instructors can use this to tailor trainings to trainees' skill level; \emph{Expert~1B} considers this mistake \textit{``a point of attention''} to \textit{``improve the training.''}

\begin{figure}[tbp]
\begin{lstlisting}
25x detect-parse: Signature missing required value "sid".
5x  detect-nocase: nocase needs preceding content option
\end{lstlisting}
    \caption{Two common Suricata errors among the trainees.}
    \label{fig:common-errors}
\end{figure}

\noindent\emph{\textbf{Insight~S-3}: Explaining detection syntax to trainees.}
The dashboard also shows instructors another common error, made by five trainees, about detection keyword order -- {\small\texttt{nocase}} vs.\ {\small\texttt{content}}. \emph{Expert~1B} thinks this suggests trainees \textit{``did not correctly interpret the meaning of the nocase keyword or that they just had a problem with the order,''} noting it is incorrect to \textit{``put nocase before content.''} Instructors can deep-dive into the underlying invalid rules (\Cref{fig:invalid_rules}): {\small\texttt{nocase}} is indeed positioned after {\small\texttt{content}}, and in the second rule a buffer keyword is set \textit{after} the only {\small\texttt{content}} keyword, causing unintended matching. \emph{Expert~1B} says that if he sees a student \textit{``struggling to move on,''} he would \textit{``definitely''} approach and \textit{``help them out with that.''}

\noindent\emph{\textbf{Insight~C-4}: Educating on detection syntax.}
Such insights led both experts to envision training enhancements. Responding to the second error from \Cref{fig:common-errors}, \emph{Expert~1A} says \textit{``it would definitely be useful if you're trying to train someone to make rules, to explain exactly how it should work,''} namely \textit{``that you should have a buffer and then a content match, and then maybe the nocase option,''} and importantly to \textit{``explain why it works in that way.''}

\begin{figure}[tbp]
\begin{lstlisting}
alert tls $HOME_NET any -> $EXTERNAL_NET [1024:65525] (tls.cert_issuer; nocase; content:"asyncrat";)
alert http any any -> any any (flow:to_client, established; content:"script"; http.uri; nocase;
\end{lstlisting}
    \caption{Invalid rules raising a Suricata error on the {\footnotesize\texttt{nocase}} keyword.}
    \label{fig:invalid_rules}
\end{figure}

\subsubsection{Example~5: Low coverage}
\begin{figure}[tbp]
    \centering
    \includegraphics[width=0.9\linewidth, trim={0 0.5cm 0 0},clip]{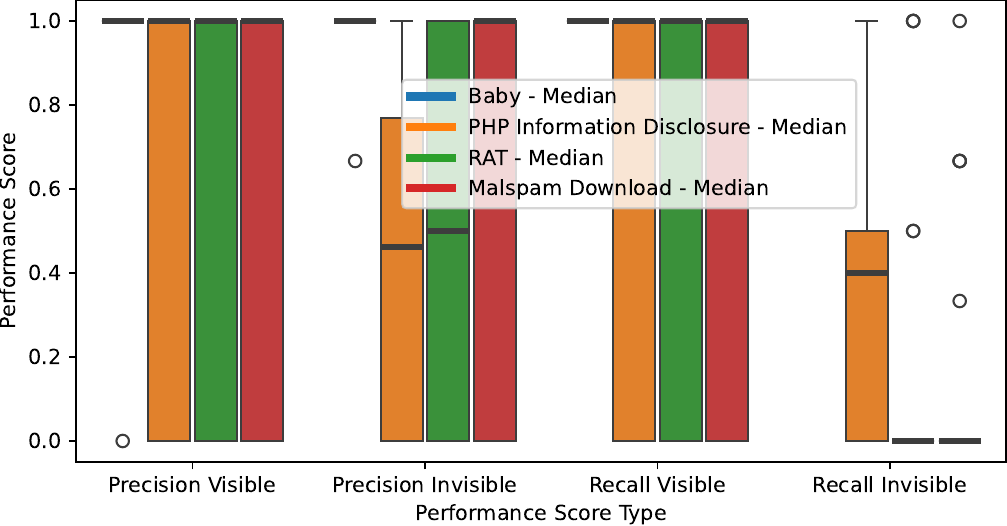}
    \caption{Distributions of precision and recall scores on (in)visible tests of all trainees.}
    \label{fig:participant_pool_precision_recall}
\end{figure}

\begin{figure}[tp]
    \centering
    \includegraphics[width=0.9\linewidth, trim={0 0.8cm 0 0},clip]{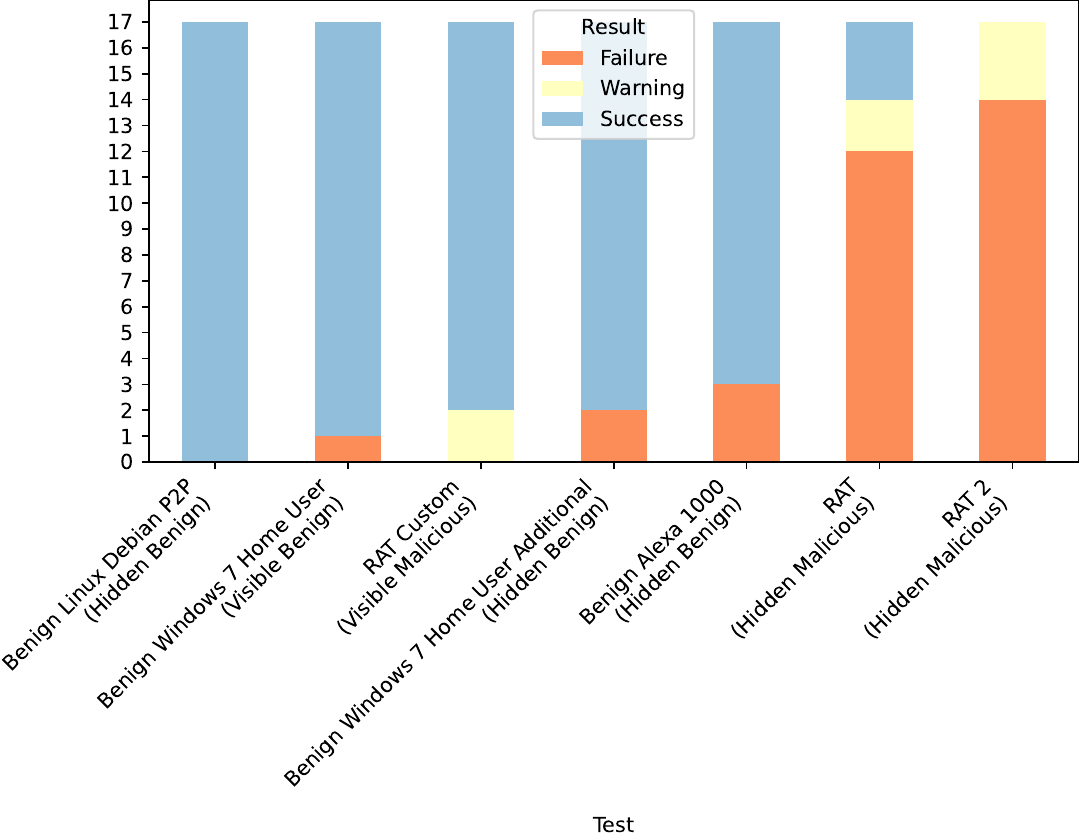}
    \caption{Trainees' test statuses for the \ac{C2} scenario.}
    \label{fig:participant_pool_rat_scenario_tests}
\end{figure}

\toolname also offers insight into trainees' coverage and specificity over time, including generalizability to unseen tests (\textbf{F2}). \Cref{fig:participant_pool_precision_recall} shows trainees consistently obtain subpar coverage (recall) in the \ac{C2} (RAT) and Reconnaissance (PHP) scenarios, indicating these rules need more generalizability. \toolname can detail exactly which \ac{C2} scenario tests trainees struggle with (\Cref{fig:participant_pool_rat_scenario_tests}): mostly the RAT and RAT $2$ tests, both hidden tests assessing coverage generalizability.

\begin{figure}[tbp]
    \centering
    \includegraphics[width=0.9\linewidth, trim={0 0.5cm 0 0},clip]{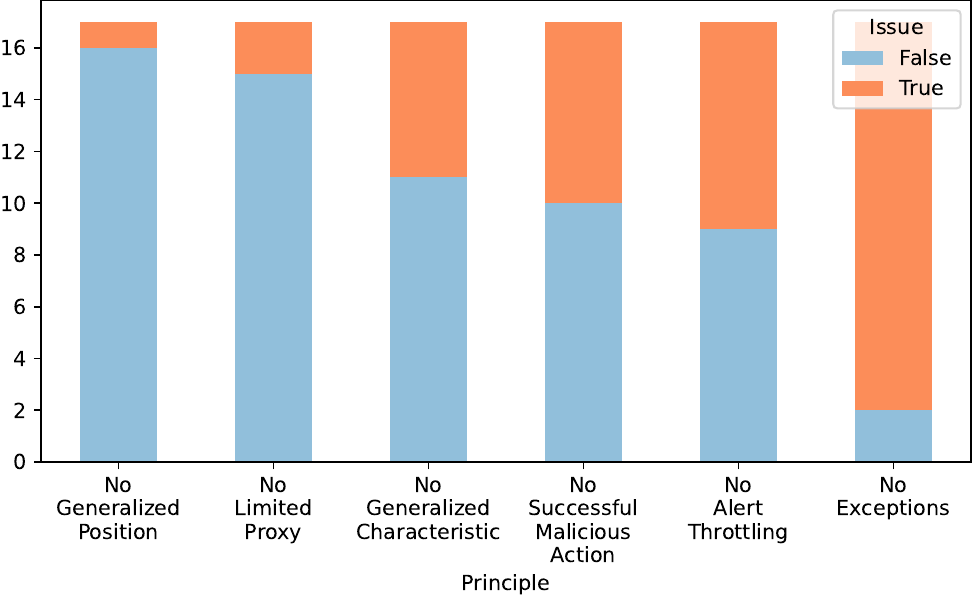}
    \caption{Adherence of rules to the design principles for the \ac{C2} scenario.}
    \label{fig:participant_pool_rat_scenario_design_principles}
\end{figure}

As discussed in \Cref{sec:framework_evaluation_dimensions}, instructors can assess rule coverage via two design principles. \Cref{fig:participant_pool_rat_scenario_design_principles} shows most trainee rules adhere only to the generalized position principle, with lower adherence to the generalized characteristic principle; instructors can inspect deviating rules via the dashboard, of which \Cref{fig:poor_coverage_rules} shows two examples.

\noindent\emph{\textbf{Insight~C-5}: Educating on detection characteristic suitability.}
The experts give two explanations for why some rules fail to generalize. Regarding the first rule from \Cref{fig:poor_coverage_rules}, \emph{Expert~1B} notes \textit{``certain shortcuts .. are taken''}, which is problematic because \textit{``using an IP address, of course, does not generalize well.''}
Regarding the second, he suggests the JA3 hash~\cite{ja3} may be inappropriate, wanting to understand \textit{``whether the hash they used is associated with the malware to start with and whether it is possible that it changes in different instances''} -- if the malware's client uses a different configuration in a different incident, the hash will not generalize.
Similarly, \emph{Expert~1A} says that \textit{``from both of these [rules] you can derive different interesting conclusions about how to adjust the training.''}
Instructors can use this to give tailored instructions on characteristics' (e.g., JA3 hashes) uniqueness to incidents and expected generalizability; \toolname also showed \emph{Expert~1A} \textit{``that in just one group of people, the level of skill and knowledge can be very, very different.''}

\begin{figure}[tp]
\begin{lstlisting}
alert tls any any -> 23.94.236.147 any (threshold: type limit, track by_rule, count 1, seconds 2000; tls.version: 0x0301;)
alert tls any any -> any any (ja3.hash; content:"fc54e0d16d9764783542f0146a98b300";)
\end{lstlisting}
    \caption{Two rules for the \ac{C2} scenario deviating from the generalized characteristic principle.}
    \label{fig:poor_coverage_rules}
\end{figure}

\subsubsection{Example~6: Low specificity}
\begin{figure*}[!tbp]
    \centering
    \includegraphics[width=0.8\linewidth, trim={0 0.8cm 0 0},clip]{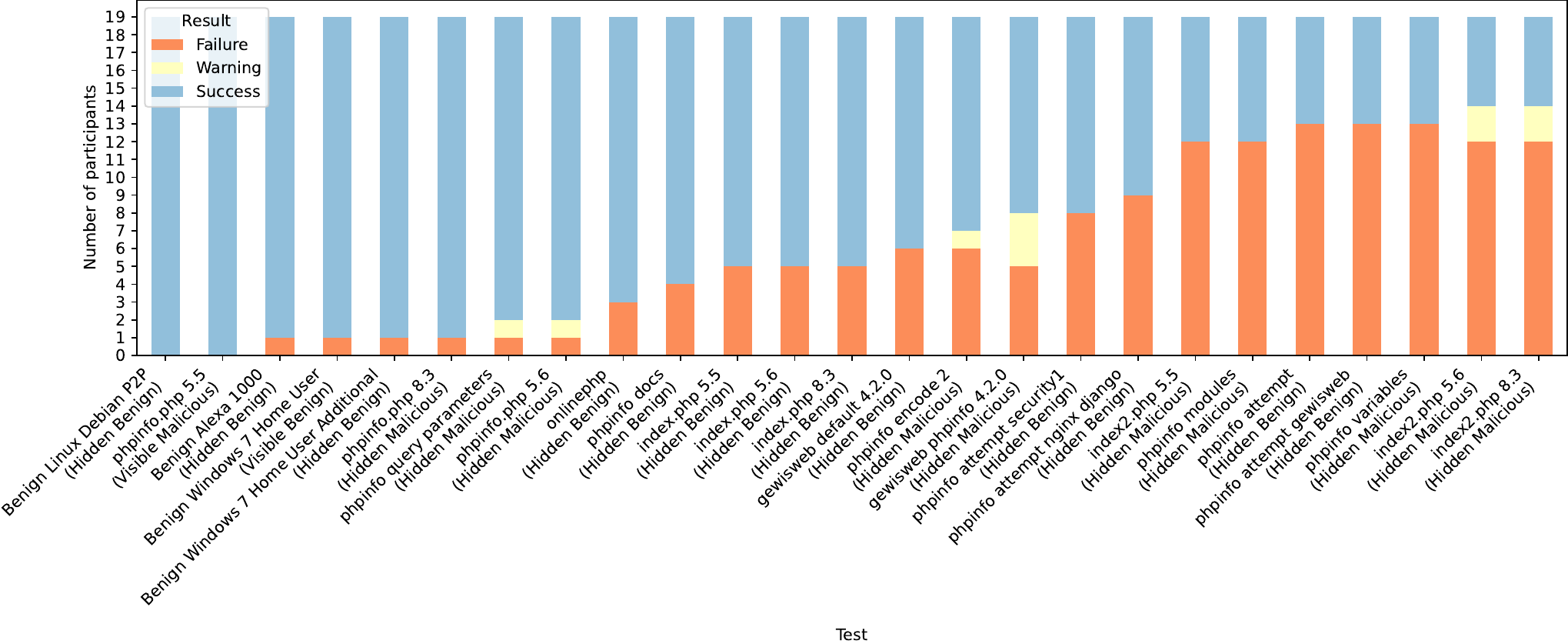}
    \caption{Trainees succeeding/failing each test for the PHP Information Disclosure scenario.}
    \label{fig:participant_pool_phpinfo_scenario_tests}
\end{figure*}

\Cref{fig:participant_pool_precision_recall} also indicates precision on invisible tests is lowest for the Reconnaissance (PHP) scenario. Like \Cref{fig:participant_pool_rat_scenario_tests}, \Cref{fig:participant_pool_phpinfo_scenario_tests} depicts trainee performance on this scenario's tests in the dashboard, showing two benign \acp{PCAP} with common \acp{FP}, both corresponding to attempted rather than successful information disclosures. As part of \textbf{F4}, \toolname collects Suricata EVE output of trainee submissions on \acp{PCAP} associated with tests, parsing it to detect the connection and payload triggering \acp{FP} -- letting instructors identify the specific triggering payloads.

\noindent\emph{\textbf{Insight~C-6}: Educating on indicators of successful malicious actions.}
\Cref{fig:fp_payload} shows the payload of an HTTP GET request triggering \acp{FP} in the final rules of eight trainees; \toolname shows the responsible rules, two represented in \Cref{fig:poor_specificity_rules}.
\emph{Expert~1A} notes \textit{``you can trigger on an attempt, .. but you need to be aware of the consequences,''} adding that analyst experience \textit{``being the recipient of the alerts of those rules''} may help rule engineers grasp that \textit{``just the attempt on its own is not super interesting.''}
The first rule lacks constraints on where the characteristic should match, triggering regardless of position in HTTP requests or responses; the second constrains the match but focuses on the HTTP URI, unindicative of \textit{success}.
Instructors can act on this by teaching characteristics' success indicativeness and detection suitability.
\toolname made \emph{Expert~1B} reflect that \textit{``the example in my lecture is mostly related to what the attacker can change in the request to evade detection,''} whereas this example made him realize he \textit{``should also focus''} on cases where \textit{``the server is not vulnerable to this particular attack,''} prompting trainees to reflect on whether \textit{``the rule would trigger on something uninteresting potentially.''}

\begin{figure}[tbp]
\begin{lstlisting}
alert http any any -> any any (content:"/phpinfo.php"; threshold: type limit, track by_src, seconds 180, count 1;)
alert http any any -> any any (content:"phpinfo.php"; http_uri;)
\end{lstlisting}
    \caption{Two rules for the Reconnaissance scenario raising \acp{FP} on the connection from \Cref{fig:fp_payload}.}
    \label{fig:poor_specificity_rules}
\end{figure}

\section{\uppercase{Discussion}}
\label{sec:external_evaluation}
\subsection{Considerations from other \acp{MSSP}}
\label{sec:status-quo}
Although interviewed experts come from major north-European \acp{MSSP}, they lack a formal training procedure, in line with challenges identified by \cite{vielberth20-soc-systematic-study-open-challenges} (\Cref{sec:background_soc_ids}). Nevertheless, both \acp{MSSP} value training: \emph{Expert~2} described their current procedure as \textit{``learn[ing] on the job,''} believing active participation is key: \textit{``just by doing something, you learn the best.''}
\emph{Expert~3A}'s \ac{MSSP} periodically runs an informal \textit{``Suricata rule writing training every half year or so,''} intended \textit{``also for new analysts, just to kind of get them warm for it.''} These trainees \textit{``don't have to be able to write rules per se''}, but the goal is ensuring they \textit{``know how it's built up,''} which \emph{Expert~3A} finds \textit{``very helpful.''}

While none of the experts had dedicated tooling for training rule engineers, \emph{Expert~3A}'s \ac{MSSP} uses proprietary tooling that \textit{``enables them to write rules''}, offering \textit{``some syntax parsing and some other checkers''} similar to \toolname (\textbf{F4}); rule engineers can also \textit{``add the PCAP to the tool''} (\textbf{F1}) to \textit{``verify whether the rule is triggering or not''} (\textbf{F4}). 

When asked what they want from such tooling, \emph{Expert~3B} said a training platform should have \textit{``some levels''} for trainees to \textit{``try to write a rule''} hands-on -- matching \toolname's \textbf{F1}, which defines scenarios with varying difficulty.
\emph{Expert~2} also wants tooling to familiarize trainees with \textit{``the language that we are using to write these detection rules,''} which \toolname does via automated feedback (\textbf{F4}). \emph{Expert~3B} would like a tool tracking rule engineer performance (\textbf{F5}) with actionable insights (\textbf{F6}) such as \textit{``the progress [of trainees] in general,''} stressing the importance of identifying when \textit{``[the instructor] needs to help this person or this group a little bit more.''}
Notably, all three experts point to cyber-range design principles~\cite{complex-yet-attainable} (\Cref{sec:background_soc_training_evaluation}) -- \textit{active participation, scenario operations, and knowledge resources} -- that \toolname implements.

\subsection{Expert discussion on \textsc{SuriTrain}}
\label{sec:suritrain-reception}
All experts, from the collaborating \ac{SOC} and the \acp{MSSP}, commented on using \toolname for detection engineering trainings. \emph{Expert~1B} explains how the hidden tests for generalizability (\textbf{F2}) aid learning: \textit{``if you fail the hidden test, and then there is a reflection moment in which you analyze together with your senior/manager/supervisor why you failed the test and what can you learn about your day-to-day job, which could be engineering a new rule or could be reviewing a community rule .. to make sure that it's good enough to be then put out.''} \emph{Expert~1A} adds, on applying \toolname and its insights: \textit{``I think the improvement of performance is almost a given if they were to use this methodology, combined with the training on it, of course.''}
The expert thinks \textit{``seeing the process that they take and the result of that process is important''} because instructors would \textit{``oftentimes only see the end result''}, possibly causing them to \textit{``be misguided in understanding how people think about a rule,''} whereas \toolname lets instructors \textit{``see the intermediary steps that they [trainees] take to get to the final rule.''}

Although \Cref{sec:case_study} showcases insights mostly from inexperienced professionals matching the typical junior \ac{SOC} analyst profile~\cite{mitre-world-class-soc}, \emph{Expert~1A} thinks \textit{``even experienced rule writers can learn from this [platform]''}, exemplified by \emph{\textbf{Insight~C-2}}: \textit{``I can also imagine it could be a very fun exercise for \ac{SOC} teams to do a \ac{CTF} .., to hone your skills, compete with your colleagues and learn things from each other.''}

\emph{Expert~2} suggests \toolname \textit{``might be useful even for people who are not writing the detection rules, but maybe people who use them,''} thinking of \ac{SOC} analysts \textit{``that are going to deal with the alerts that come from our rules''} since \textit{``it might be useful for them to understand how these rules work.''}
\emph{Expert~3A} concurs: \ac{SOC} analysts learn from \toolname \textit{``a bit about rule writing or how a rule is built up''} and can \textit{``analyze a rule better when they see a case in the \ac{SOC} and guess what the rule is meant to do without needing lots of documentation.''}
\emph{Expert~3A} thinks \toolname can be \textit{``really valuable''} for many groups: \textit{``next to rule engineers, you have technical operations, developers, researchers without specific detection engineering capacity or role, incident responders.''}
Asked about applications beyond education, \emph{Expert~1B} thought \toolname valuable \textit{``particularly in the context of training junior rule engineers at companies like Proofpoint that are doing the generation of signature on behalf of others,''} since \textit{``whatever comes out of Proofpoint is then used by thousands and thousands of organizations.''}

\subsection{Platform Enhancements}
\label{sec:envisioned-enhancements}
Practitioners are satisfied with \toolname's current state; \emph{Expert~1A} \textit{``wouldn't necessarily change a lot.''}
Although \emph{Expert~3A} thinks \textit{``for companies that do network detection and who are writing rules for that, the current values are already quite there,''} he suggests generalizing \toolname beyond network traffic since \textit{``not even all security companies are doing network detection anymore,''} explaining that \textit{``to be able to be a more used platform across various organizations, you would need something like anomaly detection and \ac{EDR} detection in it.''} He notes without a standardized \ac{EDR} solution, \textit{``you'll have to choose one \ac{EDR} and then it's already becoming hard to generalize.''}
\emph{Expert~3A} also suggested extending the platform with insight into rule resource intensity: \textit{``there are many `right' rules, there's a huge difference in [runtime] performance with a content match or, for example, a PCRE matching, and maybe even multiple content matches in a fast pattern in it,''} and \textit{``when a ruleset is becoming bigger, when you have lots of data going through, the performance downgrade is immense.''} He characterizes the {\small\texttt{pcre}} keyword's impact: \textit{you can actually have a request doing 200 milliseconds (ms), whereas the PCRE might take the 80\,000 ms.''}

\section{\uppercase{Conclusion}}
\label{sec:conclusion}
In this work, we identified \acp{MSSP} tooling and procedures for training detection engineers, and developed a framework to structure training sessions and a platform operationalizing it, supporting instructors in organizing trainings and deriving actionable insights. We showcase insights from \toolname via an application scenario at a collaborating \ac{SOC}; interviews with experts suggest consensus that the platform is valuable to their field, and that its value extends beyond the \ac{SOC} to other \acp{MSSP}.

\section*{ACKNOWLEDGEMENTS}
The authors thank all training participants.
This publication is part of the project CATRIN with file numbers {\small NWA.1215.18.003} of the research programma {\small Cybersecurity} and the project INTERSECT with file number {\small NWA.1160.18.301} of the research programme {\small NWA-ORC 2018}, which is (partly) financed by the Dutch Research Council (NWO) under the grants {\small \url{https://doi.org/10.61686/TBVWK37985}} and {\small \url{https://doi.org/10.61686/IRVKR55910}}.

\bibliographystyle{apalike}
{\small
\bibliography{main}}

\section*{\uppercase{Appendix}}
\Crefname{appendix}{Appendix}{Appendices}
\crefalias{section}{appendix}

\subsection*{\textsc{SuriTrain} Requirements}
\label{app:suritrain-requirements}
We stipulate five non-functional requirements shaping how \toolname's functionalities are implemented to support the framework.
Adaptability (\textbf{N1}) lets instructors use \toolname for varied use-cases (e.g., training or evaluation), while flexibility (\textbf{N2}) lets them shape sessions to trainees' experience and objectives.
Usability (\textbf{N3}) promotes engagement and improves the training experience.
Scalability (\textbf{N4}) ensures performance regardless of scenario or trainee count.
Portability (\textbf{N5}) ensures the platform is easy to deploy, configure, and move, since training rule engineers is not a daily activity.

\subsection*{Additional figures}
\label{app:additional_figures}

\begin{figure}[!bp]
\begin{lstlisting}
8x  (2024-06-26T14:54:51.573959+0000, TCP, 10.8.0.7, 48722, 84.25.5.41, 80)
GET /phpinfo.php HTTP/1.1
Host: phpinfo.foobar.net
User-Agent: Mozilla/5.0 (Windows NT 10.0; Win64; x64; rv:127.0) Gecko/20100101 Firefox/127.0
\end{lstlisting}
    \caption{Packet payload and connection identifiers of a common \ac{FP} in the \textit{phpinfo attempt} test.}
    \label{fig:fp_payload}
\end{figure}

\end{document}